# Tailoring $Ni^{2+}$ and $Cr^{3+}$ Luminescence through Spinel Compositional Engineering for Near-Infrared Thermometry

**Maja Szymczak[a,*], Fang Zhao [b], Damian Szymański[a], Xinguo Zhang[c], Lukasz Marciniak[a]**

[a] Institute of Low Temperature and Structure Research Polish Academy of Sciences, Okolna 2, 50-422 Wroclaw, Poland

[b] Faculty of Chemistry, Adam Mickiewicz University, Uniwersytetu Poznańskiego 8, 61-614 Poznań, Poland

[c] NMPA Key Laboratory for Research and Evaluation of Drug Metabolism & Guangdong Provincial Key Laboratory of New Drug Screening & Guangdong-Hongkong-Macao Joint Laboratory for New Drug Screening, School of Pharmaceutical Sciences, Southern Medical University, Guangzhou 510515, Guangdong, China

*corresponding author: m.szymczak@intibs.pl

## Abstract

Near-infrared luminescence offers significant potential for remote temperature sensing due to reduced light scattering and improved signal penetration in optically complex media. Combining luminescent ions emitting in well-separated spectral regions is particularly attractive, as it enables independent signal detection and opens opportunities for ratiometric temperature imaging. Among ionic combinations which meet both these requirements, $Cr^{3+}$ and $Ni^{2+}$ ions are especially promising due to their distinct emission characteristics and complementary thermal responses. Here, we systematically investigate the $Mg_{1-x}Zn_xAl_{2-y}Ga_yO_4$ spinel family co-doped with $Cr^{3+}$ and $Ni^{2+}$ ions to elucidate the influence of host composition on their luminescence properties and thermometric performance. The temperature-dependent evolution of emission spectra and luminescence kinetics is exploited to develop multiple thermometric readouts. The highest relative thermal sensitivities for ratiometric approaches based exclusively on $Cr^{3+}$ and $Ni^{2+}$ emissions reach 1.13% $K^{-1}$ for $MgGa_2O_4$ and 2.5% $K^{-1}$ for $Mg_{0.5}Zn_{0.5}Ga_2O_4$, respectively, whereas the dual-ion ratiometric approach provides a sensitivity of approximately 2% $K^{-1}$ at elevated temperatures. Furthermore, luminescence kinetics-based thermometry enables a maximum relative sensitivity of 1.44% $K^{-1}$ for $MgAlGaO_4$. Importantly, both the magnitude of the relative thermal sensitivity and the temperature at which its maximum is attained strongly depend on the host composition and the selected spectroscopic readout. These findings demonstrate that combining compositional engineering with the appropriate selection of thermometric parameters enables the rational design of highly sensitive luminescent thermometers optimized for specific operating temperature ranges.

## Introduction

Near-infrared (NIR) luminescence offers considerable potential for remote optical temperature sensing, particularly in industrial applications involving optically complex environments, where light scattering, absorption, and background interference can significantly affect measurement reliability. Although luminescent thermometers operating in the visible spectral range provide a straightforward approach to temperature monitoring, including direct visualization of temperature changes, their applicability may be limited by the optical properties of the surrounding medium. In this context, NIR-emitting phosphors have attracted increasing attention due to generally reduced light scattering at longer wavelengths and the possibility of temperature monitoring through selected spectral transmission windows. Furthermore, extending luminescent thermometry towards the NIR spectral region opens new opportunities for temperature monitoring in environments where conventional visible-emission-based approaches are less effective.[1–4] Among the various NIR-active ions, transition metal ions are particularly attractive due to the strong dependence of their electronic structure on the local coordination environment. Unlike most lanthanide ions, whose optically active electrons are shielded from the surrounding ligands, the optical properties of transition metal ions can be effectively modified through compositional and structural engineering of the host material. Consequently, variations in the chemical composition of the host lattice may significantly affect the emission spectral profile, luminescence kinetics, and thermal quenching behavior, providing opportunities to tailor the thermometric response of the resulting phosphors.[5–8] In this regard, $Ni^{2+}$ ions are particularly promising owing to their broadband NIR emission and strong sensitivity to the local crystal-field environment, which significantly influences their temperature-dependent luminescence properties.[9–11] An especially promising strategy involves combining $Ni^{2+}$ with $Cr^{3+}$ ions in a single host lattice. To date, $Cr^{3+}/Ni^{2+}$ co-doped phosphors have received relatively limited research attention, with only a few studies demonstrating their potential for NIR light-emitting devices and optical pressure and temperature sensing.[12–16] This combination offers several important advantages. First, the substantial spectral separation between the deep-red/NIR emission of $Cr^{3+}$ and the NIR emission of $Ni^{2+}$ enables their independent detection using wavelength-selective optical filters. This feature is particularly attractive for spatial temperature mapping, allowing ratiometric imaging approaches commonly employed for visible-emitting phosphors to be extended towards longer wavelengths.[17–21] Second, the markedly different thermal responses of $Cr^{3+}$ and $Ni^{2+}$ provide a favorable basis for highly sensitive ratiometric thermometry. While $Ni^{2+}$ emission typically undergoes pronounced thermal quenching, the emission associated with the $^2E \rightarrow {}^4A_2$ electronic transition of $Cr^{3+}$ can exhibit considerably greater thermal stability, resulting in substantial temperature-dependent changes in their emission intensity ratio. Moreover, the possibility of $Cr^{3+} \rightarrow Ni^{2+}$ energy transfer introduces an additional mechanism that may influence the thermometric response. Owing to the stronger absorption of $Cr^{3+}$ ions in the blue spectral region compared to $Ni^{2+}$, $Cr^{3+}$ can act as an efficient sensitizer, providing an indirect excitation pathway for $Ni^{2+}$ ions and significantly enhancing their NIR emission. This is particularly advantageous for luminescence thermometry, as an enhanced NIR emission intensity may improve the signal-to-noise ratio and, consequently, the precision of temperature determination. Importantly, the thermometric potential of such co-doped systems is not restricted to the emission intensity ratio of the two optically active ions. Temperature-induced changes in the spectral profiles and luminescence kinetics of both $Cr^{3+}$ and $Ni^{2+}$ ions provide additional possibilities for temperature determination.[12] The availability of multiple spectroscopic readouts within a single phosphor is particularly advantageous, as individual thermometric parameters may exhibit different sensitivities and operating temperature ranges. Therefore, the appropriate selection of a temperature-dependent luminescence parameter, combined with optimization of the host composition, may enable the development of multifunctional luminescent thermometers with complementary thermometric characteristics.

Among inorganic host materials, oxide spinels represent a particularly attractive platform for investigating composition-dependent luminescence phenomena due to their high compositional flexibility and structural diversity. Their general $AB_2O_4$ structure accommodates a wide range of cations distributed between tetrahedral and octahedral sites, with the degree of cation inversion strongly dependent on the chemical composition. The possibility of introducing isovalent substitutions at both cationic sublattices enables modification of the local structural environment of optically active ions while preserving the general spinel structure. In particular, the partial or complete substitution of $Mg^{2+}$ by $Zn^{2+}$ and $Al^{3+}$ by $Ga^{3+}$ may affect the cation distribution, metal-oxygen bond lengths, local structural distortions, and, consequently, the crystal-field strength experienced by the incorporated transition metal ions.[22–25] Such compositional modifications are expected to influence not only the emission spectral profiles of $Cr^{3+}$ and $Ni^{2+}$ but also their luminescence kinetics, thermal quenching behavior, and interionic energy transfer. These features make spinels particularly suitable for establishing composition-structure-luminescence relationships and exploring their implications for luminescent thermometry. Despite these advantages, systematic investigations into how host lattice composition affects the luminescence and thermometric performance of $Cr^{3+}/Ni^{2+}$ co-doped materials remain limited. In particular, understanding the relationships between cation distribution, local structural environment, and temperature-dependent luminescence properties is essential for the rational optimization of their thermometric performance. Furthermore, it remains unclear whether a given host composition can simultaneously provide favorable thermometric characteristics for different spectroscopic readouts or whether the optimal composition strongly depends on the selected temperature-dependent luminescence parameter. Accordingly, in this work, a series $Mg_{1-x}Zn_xAl_{2-y}Ga_yO_4$ spinels co-doped with $Cr^{3+}$ and $Ni^{2+}$ ions was systematically investigated to establish correlations between host composition, luminescence properties, and thermometric performance. Particular attention was devoted to elucidating how compositional modifications affect the temperature-dependent emission spectra and luminescence kinetics of both optically active ions. Several thermometric approaches were explored, including luminescence intensity ratios derived from the emission of individual ions, the emission intensity ratio of $Cr^{3+}$ and $Ni^{2+}$, and luminescence kinetics-based readouts. By combining compositional engineering with the selection of appropriate spectroscopic parameters, this work aims to establish guidelines for the rational design of NIR-emitting luminescent thermometers with enhanced relative thermal sensitivity and thermometric characteristics tailored to specific operating temperature ranges.

## 2. Experimental Section

### *Materials*

All precursors for the synthesis were used without additional purification: $Zn(NO_3)_2 \cdot 6H_2O$ (Alfa Aesar, 99.998% of purity), $Mg(NO_3)_2 \cdot 6H_2O$ (Alfa Aesar, 99.999% of purity), $Ga_2O_3$ (Alfa Aesar, 99.999% of purity), $Al_2O_3$ (Alfa Aesar, 99.995% of purity), $NiCl_2 \cdot 6H_2O$ (Alfa Aesar, min. 99.995% of purity) and $Cr(NO_3)_3 \cdot 9H_2O$ (Alfa Aesar, min. 99.99% of purity).

### *Synthesis*

Spinel powders with different cationic compositions, namely $MgAl_2O_4$, $Mg_{0.5}Zn_{0.5}Al_2O_4$, $ZnAl_2O_4$, $MgGa_2O_4$, $Mg_{0.5}Zn_{0.5}Ga_2O_4$, $ZnGa_2O_4$, $MgAlGaO_4$ and $ZnAlGaO_4$, co-doped with 0.8%$Cr^{3+}$ and 0.8%$Ni^{2+}$ ions, were synthesized using a conventional high-temperature solid-state reaction method. The starting reagents were weighed in appropriate stoichiometric ratios and thoroughly ground in an agate mortar, with a few drops of hexane added to facilitate homogenization. The resulting precursor mixtures were transferred into ceramic crucibles and heated in air at 1573 K for 6 h, using a heating rate of 10 K $min^{-1}$. After calcination, the samples were allowed to cool naturally to room temperature inside the furnace. Finally, the obtained products were reground to yield fine, homogeneous powders suitable for further characterization.

### *Characterization*

The crystal structure and phase purity of the synthesized materials were examined by powder X-ray diffraction (XRD) using a PANalytical X’Pert Pro diffractometer equipped with Ni-filtered Cu $K\alpha$ radiation, operating at 40 kV and 30 mA. The morphology and chemical composition of the obtained powders were investigated by scanning electron microscopy (SEM) with an FEI Nova NanoSEM 230 microscope equipped with an energy dispersive spectroscopy (EDS) detector (EDAX Apollo X Silicon Drift Correction) featuring an energy resolution better than 135 eV. For SEM and EDS measurements, the powders were dispersed in methanol, drop-cast onto carbon-coated aluminum stubs, and dried under an infrared lamp prior to examination. SEM images were acquired at an accelerating voltage of 5.0 kV in beam deceleration mode to improve surface resolution and minimize charging effects. EDS elemental mapping was performed at an accelerating voltage of 30.0 kV to investigate the distribution and homogeneity of the constituent elements in the investigated sample

The spectroscopic properties of the synthesized materials were investigated using an FLS1000 fluorescence spectrometer (Edinburgh Instruments). Photoluminescence excitation spectra were recorded using a 450 W xenon arc lamp, while emission spectra and luminescence decay profiles were measured upon 445 nm excitation (laser diode). The decay curves were fitted using a biexponential function:

$$\tau_{avr} = \frac{A_1\tau_1^2 + A_2\tau_2^2}{A_1\tau_1 + A_2\tau_2} \tag{1}$$

$$I(t) = I_0 + A_1 \cdot \exp\left(-\frac{t}{\tau_1}\right) + A_2 \cdot \exp\left(-\frac{t}{\tau_2}\right) \tag{2}$$

where $\tau_1$ and $\tau_2$ represent the individual decay time components, while $A_1$ and $A_2$ denote their corresponding pre-exponential amplitudes obtained from the biexponential fitting. Temperature-dependent luminescence measurements were performed using a Linkam THMS600 heating-cooling stage. The temperature stability and set-point resolution were both 0.1 K. To ensure thermal equilibrium, the samples were maintained at each selected temperature for 2 min before acquiring the spectroscopic data.

## 3. Results and discussion

The family of $AB_2O_4$-type spinels represented by $Mg_{1-x}Zn_xAl_{2-y}Ga_yO_4$ offers unique opportunities for tailoring the luminescence properties of optically active ions through modifications of the chemical composition and cation distribution between tetrahedral and octahedral sites.[22–26] Depending on the site preferences of $Mg^{2+}/Zn^{2+}$ and $Al^{3+}/Ga^{3+}$ ions, these materials can exhibit different degrees of cation inversion, ranging from predominantly normal to inverse spinel structures (Figure 1a). This structural variability is particularly important for $Ni^{2+}$ and $Cr^{3+}$ ions, whose spectroscopic properties are highly sensitive to their local coordination environments and crystal field strength. Accordingly, spinels with systematically varied $Mg^{2+}/Zn^{2+}$ and $Al^{3+}/Ga^{3+}$ ratios, co-doped with $Ni^{2+}$ and $Cr^{3+}$, were synthesized using a conventional solid-state reaction method. XRD analysis confirmed the formation of single-phase spinel structures without detectable secondary phases, including the successful formation of solid solutions for compositions containing mixed $Mg^{2+}/Zn^{2+}$ and/or $Al^{3+}/Ga^{3+}$ cations (Figure 1b). The diffraction patterns exhibited clear composition-dependent shifts in reflection positions, indicating changes in the unit cell dimensions. Rietveld refinement revealed several distinct trends in the lattice parameter $a$ (Figure 1c). First, Al-based spinels exhibited smaller unit cells than their Ga-based counterparts, consistent with the smaller ionic radius of $Al^{3+}$ (0.535 Å) compared to $Ga^{3+}$ (0.620 Å) in octahedral coordination[27]. As expected, compositions containing equal amounts of $Al^{3+}$ and $Ga^{3+}$ showed intermediate lattice parameters. Interestingly, $Mg^{2+}/Zn^{2+}$ substitution had a substantially stronger effect on the lattice parameter $a$ of Ga-based spinels than on Al-based compositions. In aluminates, the strong preference of $Al^{3+}$ for octahedral sites favors predominantly normal spinel structures, although partial inversion cannot be excluded. Its quantitative determination by conventional XRD is particularly challenging due to the nearly identical X-ray scattering factors of $Mg^{2+}$ and $Al^{3+}$. Consequently, replacing $Mg^{2+}$ with $Zn^{2+}$ resulted in relatively small variations in a, ranging from 8.079 to 8.089 Å. In contrast, gallate spinels exhibit greater flexibility in cation distribution. In $ZnGa_2O_4$, $Zn^{2+}$ exhibits a stronger preference for tetrahedral coordination than $Ga^{3+}$, favoring the occupation of tetrahedral sites by $Zn^{2+}$ and octahedral sites by $Ga^{3+}$, thereby stabilizing the normal spinel structure. In contrast, $Mg^{2+}$ has a much weaker preference for tetrahedral coordination, allowing $Ga^{3+}$ to preferentially occupy tetrahedral sites while $Mg^{2+}$ is redistributed to octahedral positions, promoting the formation of an inverse spinel structure.[27–29] These differences in cation distribution, combined with ionic size effects, may account for the more pronounced variation in $a$ among Ga-based spinels, ranging from 8.277 Å for $MgGa_2O_4$ to 8.329 Å for $ZnGa_2O_4$.

The morphology and elemental distribution were further investigated for two representative compositions, $Mg_{0.5}Zn_{0.5}Ga_2O_4$ and $ZnAlGaO_4$ (Figures 1d,e). SEM images revealed irregularly shaped microcrystals with well-defined edges, consistent with the high-temperature solid-state synthesis conditions. EDS elemental mapping further confirmed a homogeneous spatial distribution of the constituent elements, including $Ni^{2+}$ and $Cr^{3+}$ dopants, with no apparent elemental segregation within the analyzed regions.

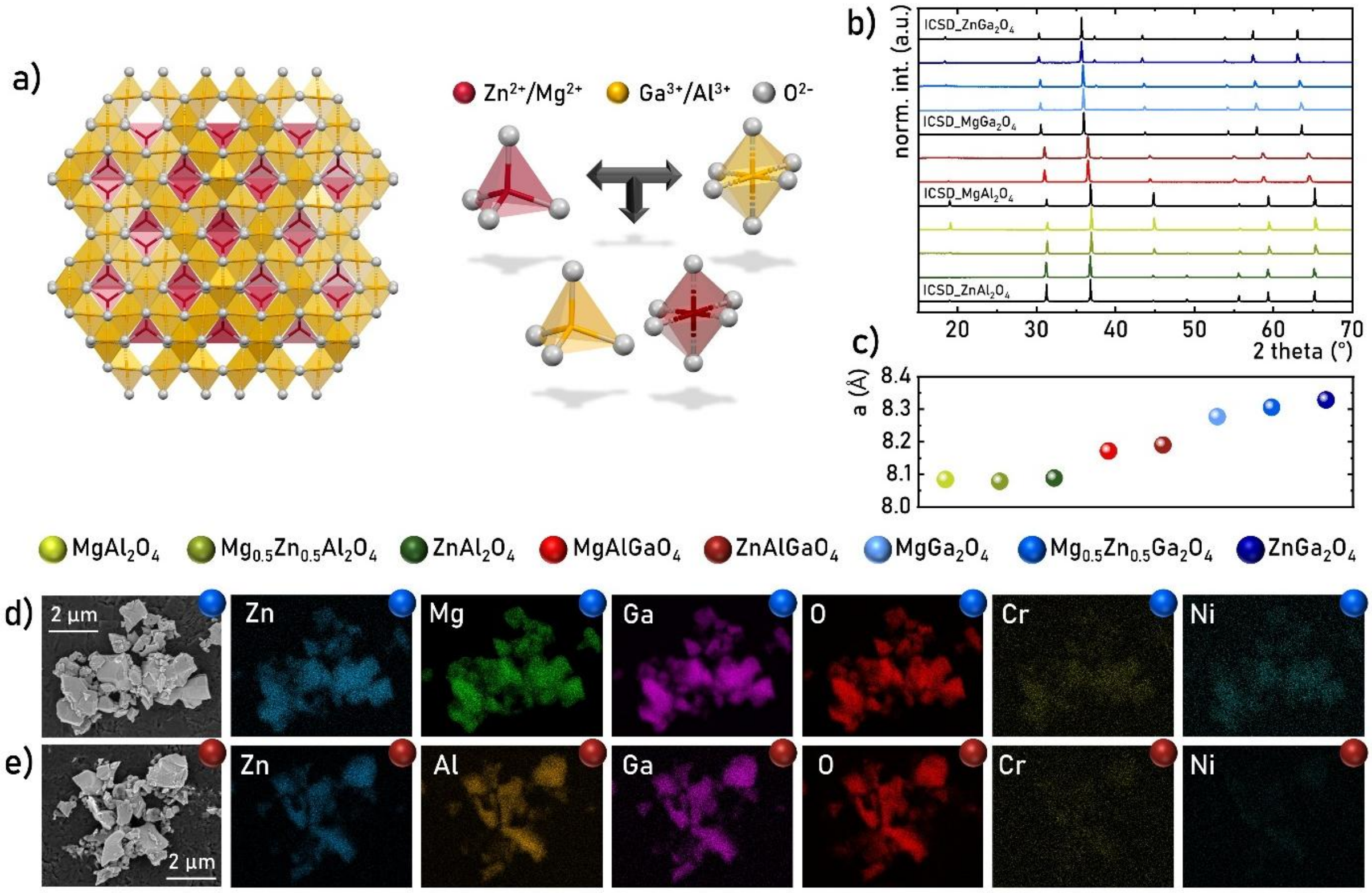

**Figure 1.** Representative crystal structure of $Mg_{1-x}Zn_xAl_{2-y}Ga_yO_4$ spinels, accompanied by schematic illustrations of cation inversion between $Mg^{2+}/Zn^{2+}$ and $Al^{3+}/Ga^{3+}$ ions at tetrahedral and octahedral sites - a). XRD patterns - b) of $Mg_{1-x}Zn_xAl_{2-y}Ga_yO_4$:$Cr^{3+}$, $Ni^{2+}$, together with composition-dependent variations in the lattice parameter $a$ - c). Representative SEM images and corresponding EDS elemental maps showing the spatial

distribution of Zn, Mg, Al, Ga, O, Ni, and Cr in $Mg_{0.5}Zn_{0.5}Ga_2O_4$ - d) and $ZnAlGaO_4$ - e) spinels doped with $Cr^{3+}$, $Ni^{2+}$.

$Cr^{3+}$ and $Ni^{2+}$ ions, characterized by $3d^3$ and $3d^8$ electronic configurations, respectively, exhibit luminescence properties that are strongly dependent on their local coordination environments, as illustrated by the corresponding Tanabe-Sugano diagrams.[30] In the case of $Cr^{3+}$ ions, two characteristic types of emission can be distinguished: narrow-band emission originating from the spin-forbidden $^2E_g \rightarrow {}^4A_{2g}$ transition and broad-band emission associated with the spin-allowed $^4T_{2g} \rightarrow {}^4A_{2g}$ transition (Figure 2a). The dominant emission mechanism is determined by the relative energies of the $^2E$ and $^4T_2$ excited states, which depend on the crystal field strength. While the energy of the $^2E$ level is relatively insensitive to changes in the crystal field, the $^4T_2$ level exhibits a pronounced dependence on the $Dq/B$ parameter. Consequently, the luminescence characteristics of $Cr^{3+}$ can be effectively modified through both external stimuli, such as pressure, and internal factors, including compositional modifications of the host material.[31,32] A similar dependence on the local crystal field is observed for $Ni^{2+}$ ions, whose near-infrared luminescence in an octahedral coordination environment predominantly originates from the $^3T_{2g} \rightarrow {}^3A_{2g}$ transition (Figure 2a). Unlike the narrow-band $^2E$ emission of $Cr^{3+}$, the broad-band emissions of both $Cr^{3+}$ and $Ni^{2+}$ are particularly sensitive to changes in their local coordination environments. Variations in the crystal field strength directly affect the energies of the $^4T_2$ and $^3T_2$ excited states of $Cr^{3+}$ and $Ni^{2+}$, respectively, resulting in spectral shifts of their emission bands. Furthermore, modifications in the relative positions of the excited states may affect the thermally activated relaxation pathways and the energy barriers associated with nonradiative processes. Together with changes in electron-phonon coupling, these effects can significantly influence the thermal quenching behavior and, consequently, the thermometric performance of the phosphors.[31–33] Therefore, careful selection and compositional modification of the host lattice provide an effective strategy for controlling both the spectral characteristics and temperature-dependent luminescence properties of $Cr^{3+}$- and $Ni^{2+}$-based materials. In the investigated $Mg_{1-x}Zn_xAl_{2-y}Ga_yO_4$:$Cr^{3+}$, $Ni^{2+}$ spinel series, the emission spectra exhibit two characteristic contributions: narrow-band $Cr^{3+}$ emission associated with the $^2E_g \rightarrow {}^4A_{2g}$ electronic transition, located in the red spectral region at approximately 700 nm, and broad-band $Ni^{2+}$ emission originating from the $^3T_{2g} \rightarrow {}^3A_{2g}$ electronic transition in the NIR region, around 1300 nm (Figure 2b). Significant composition-dependent changes were observed in both the spectral position of the $Ni^{2+}$ emission band and the intensity ratio between $Ni^{2+}$ and $Cr^{3+}$ and emission bands.

Several distinct trends can be identified in the spectral position of the $Ni^{2+}$ emission band (Figure 2c). For the Al-based spinels, increasing the $Zn^{2+}$ content results in a progressive blueshift of the $Ni^{2+}$ emission maximum, from 1258.2 nm for $MgAl_2O_4$ to 1204.9 nm for $ZnAl_2O_4$, indicating an increase in the crystal field strength experienced by $Ni^{2+}$ ions. This behavior may be associated with changes in the local octahedral environment induced by the substitution of $Mg^{2+}$ with $Zn^{2+}$ in the tetrahedral sublattice. In particular, the larger ionic radius of tetrahedrally coordinated $Zn^{2+}$ compared with $Mg^{2+}$ may modify the structural parameters of the neighboring octahedral sites, thereby affecting the crystal field acting on $Ni^{2+}$ ions. Interestingly, the opposite trend is observed for the Ga-based spinels. The $Ni^{2+}$ emission maximum shifts from 1256.65 nm in $MgGa_2O_4$ to 1302.48 nm in $ZnGa_2O_4$, suggesting a stronger crystal field in the Mg-containing compound. This contrasting behavior can be associated with differences in the cation distribution and degree of spinel inversion. $ZnGa_2O_4$ predominantly adopts a normal spinel structure, in which $Zn^{2+}$ ions strongly prefer tetrahedral sites, while $Ga^{3+}$ ions occupy octahedral positions. In contrast, $Mg^{2+}$ exhibits a weaker preference for tetrahedral coordination, allowing $Ga^{3+}$ ions to partially occupy tetrahedral sites and $Mg^{2+}$ ions to enter octahedral positions, resulting in a partially inverse spinel structure. Consequently, the local coordination environment of $Ni^{2+}$ ions differs considerably with $Mg^{2+}$/$Zn^{2+}$ substitution. The redistribution of $Mg^{2+}$ and $Ga^{3+}$ between the crystallographic sites may modify the local $Ni^{2+}$-$O^{2-}$ bond lengths, octahedral distortions, and crystal field strength.

These structural differences provide a possible explanation for the observed shift of the $Ni^{2+}$ emission band toward shorter wavelengths with increasing Mg content. Nevertheless, a quantitative evaluation of the crystal field parameters, particularly $Dq$ and the Racah parameter $B$, would provide further insight into the relationship between the cation distribution and the electronic structure of $Ni^{2+}$ ions. However, such an analysis is complicated by the different degrees of cation inversion across the investigated spinel compositions, resulting in variations in the local coordination environments of the optically active ions and, consequently, their spectroscopic properties. Furthermore, the partial inversion of the spinel structure introduces additional complexity, as $Ni^{2+}$ ions may substitute not only for $Ga^{3+}$ but also for $Mg^{2+}$ occupying octahedral sites. This may result in $Ni^{2+}$ centers experiencing different local coordination environments and crystal field strengths, leading to overlapping spectral contributions and complicating the unambiguous assignment of individual electronic transitions.

In addition to the spectral shifts, substantial changes in the $Ni^{2+}/Cr^{3+}$ emission intensity ratio were observed across the investigated spinel compositions (Figure 2d). For the Al-based spinels, this ratio increases from 1.69 for $MgAl_2O_4$, through 3.00 for $Mg_{0.5}Zn_{0.5}Al_2O_4$, to 4.61 for $ZnAl_2O_4$.Even higher values were obtained for compositions containing equal proportions of $Al^{3+}$ and $Ga^{3+}$, reaching 4.63 and 6.08 for the Mg- and Zn-containing samples, respectively. Among the Ga-based spinels, $MgGa_2O_4$ exhibits the highest $Ni^{2+}/Cr^{3+}$ emission intensity ratio of 6.42, whereas increasing the $Zn^{2+}$ content results in its gradual decrease, more than 2-times. Interestingly, these trends appear to correlate with variations in the crystal field strength, suggesting that the local coordination environment plays an important role in controlling the relative contributions of $Cr^{3+}$ and $Ni^{2+}$ emission bands. However, the observed changes cannot be attributed exclusively to crystal field effects. The relative emission intensities may also be influenced by differences in radiative and nonradiative relaxation probabilities, excitation efficiencies, and the efficiency of $Cr^{3+} \rightarrow Ni^{2+}$ energy transfer. Therefore, the observed composition-dependent changes in the $Ni^{2+}/Cr^{3+}$ intensity ratio most likely result from the combined effects of crystal field modifications, local structural distortions, and changes in the excitation and relaxation pathways.

To gain further insight into the excitation mechanisms of the investigated materials, excitation spectra were recorded by monitoring the emission wavelengths of both $Cr^{3+}$ and $Ni^{2+}$ ions for co-doped $ZnAlGaO_4$ (Figure 2e). When monitoring the $Cr^{3+}$ emission, two broad excitation bands were observed at approximately 24.680 and 18.450 $cm^{-1}$, corresponding to the spin-allowed $^4A_2 \rightarrow {}^4T_1$ and $^4A_2 \rightarrow {}^4T_2$ electronic transitions of $Cr^{3+}$, respectively. In contrast, the excitation spectra monitored at the $Ni^{2+}$ emission maximum exhibit broader features, which can be attributed to the overlap of the $Cr^{3+}$ excitation bands and the $Ni^{2+}$ excitation bands corresponding to the $^3A_2 \rightarrow {}^3T_1(^3F)$ and $^3A_2 \rightarrow {}^3T_1(^3P)$ electronic transitions. The presence of $Cr^{3+}$-related excitation contributions suggests the occurrence of $Cr^{3+} \rightarrow Ni^{2+}$ energy transfer. Additionally, a lower-energy excitation band associated with the $^3A_2 \rightarrow {}^3T_2$ electronic transition of $Ni^{2+}$ below 12,000 $cm^{-1}$ was observed. A comparison of the excitation spectra for all the samples recorded for both monitored emissions is provided in the SI (Figures S1 and S2).

The luminescence decay kinetics were further investigated by monitoring the emission maxima of $Cr^{3+}$ and $Ni^{2+}$ ions (Figure 2f). In general, the $Ni^{2+}$ emission exhibits shorter luminescence decay than the $Cr^{3+}$ emission across the investigated compositions. For the Al-based spinels, the lifetime of the $Cr^{3+}$ $^2E$ excited state increases with increasing $Zn^{2+}$ content, reaching 4.01, 5.74, and 6.79 ms for $MgAl_2O_4$, $Mg_{0.5}Zn_{0.5}Al_2O_4$, and $ZnAl_2O_4$, respectively. The mixed Al/Ga spinels exhibit shorter $Cr^{3+}$ $\tau_{avr}$ of approximately 3.52 and 3.86 ms, for Mg- and Zn-based samples. For the Ga-based compositions, a shorter $Cr^{3+}$ lifetime was observed in $ZnGa_2O_4$ compared with $MgGa_2O_4$, with values of 2.67 ms and 3.65 ms, respectively. These differences indicate that modifications in the host composition and cation distribution affect the relaxation dynamics of the $Cr^{3+}$ excited state. Such changes may arise from variations in the local crystal field, structural disorder, and nonradiative relaxation probabilities. Furthermore, possible differences in the $Cr^{3+}$ → $Ni^{2+}$ energy transfer efficiency may contribute to the observed variations in the $Cr^{3+}$ decay kinetics. In contrast, the luminescence decay kinetics of $Ni^{2+}$ ions were only slightly affected by the host composition, with lifetimes ranging from 1.63 ms for $ZnAl_2O_4$ to 2.29 ms for $ZnGa_2O_4$.

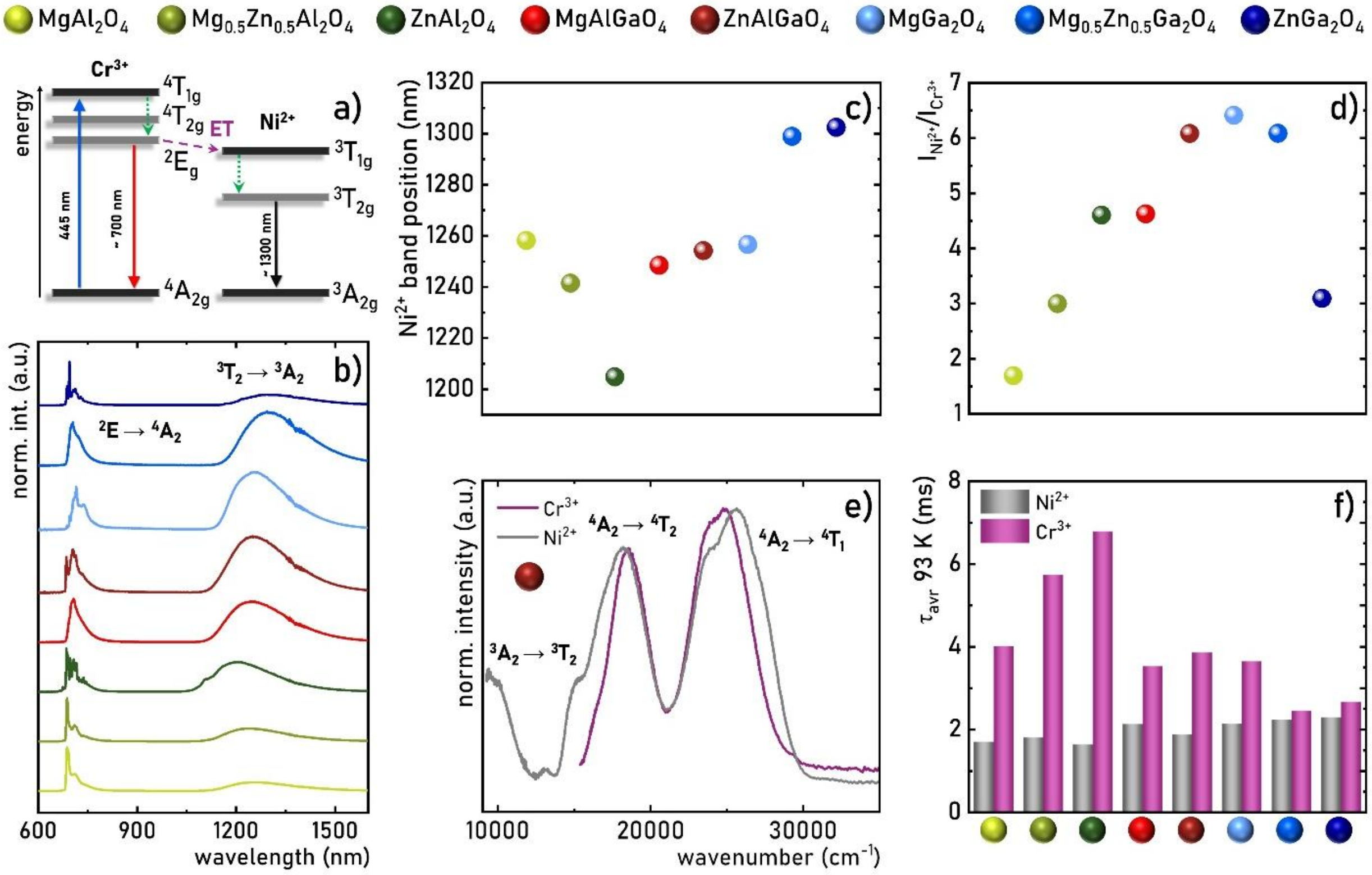

**Figure 2.** Schematic energy-level diagrams of $Cr^{3+}$ and $Ni^{2+}$ ions -a). Emission spectra recorded at 93 K upon $\lambda_{exc}$ = 445 nm - b), $Ni^{2+}$ band position -c) and the $Ni^{2+}/Cr^{3+}$ emission intensity ratio - d) for $Mg_{1-x}Zn_xAl_{2-y}Ga_yO_4$:$Cr^{3+}$, $Ni^{2+}$. Comparison of excitation spectra monitored at 700 nm ($Cr^{3+}$) and 1300 nm ($Ni^{2+}$) for $ZnAlGaO_4$:$Cr^{3+}$, $Ni^{2+}$ at 93 K - e). $\tau_{avr}$ (93 K) of $Mg_{1-x}Zn_xAl_{2-y}Ga_yO_4$:$Cr^{3+}$, $Ni^{2+}$ at 93 K monitored at 700 nm ($Cr^{3+}$) and 1300 nm ($Ni^{2+}$) -f).

To investigate the thermometric properties of the $Mg_{1-x}Zn_xAl_{2-y}Ga_yO_4$ phosphors, temperature-dependent luminescence measurements were performed over the 93-573 K range upon 445 nm excitation. The normalized 2D emission maps revealed pronounced composition-dependent differences in the spectral profiles of both $Cr^{3+}$ and $Ni^{2+}$ ions (Figure 3a). Emission spectra for all the samples are available in SI in Figure S3. In general, increasing temperature resulted in thermal quenching and broadening of the emission bands of both activators, although the magnitude of these effects varied considerably among the investigated compositions. The temperature-induced changes in the emission spectral profile are particularly evident for $Cr^{3+}$ ions, for which the relative contribution of the broadband $^4T_2 \rightarrow {}^4A_2$ emission gradually increases at the expense of the narrow emission lines associated with the $^2E \rightarrow {}^4A_2$ electronic transition. This behavior can be attributed to the thermally activated population of the higher-energy $^4T_2$ state from the $^2E$ state.[7,34] A detailed analysis of the integrated emission intensities revealed distinct thermal responses of $Cr^{3+}$ and $Ni^{2+}$ ions. For $Ni^{2+}$ (Figure 3c), a monotonic decrease in emission intensity with increasing temperature was observed for all compositions except $ZnGa_2O_4$. In contrast, the $Cr^{3+}$ emission exhibited considerably greater thermal stability, with some compositions showing an initial enhancement of luminescence intensity. Specifically, for $ZnAlGaO_4$, the $Cr^{3+}$ emission intensity increased with temperature up to approximately 400 K, whereas the remaining compositions generally exhibited a gradual decrease. Notably, the extent of $Cr^{3+}$ thermal quenching was substantially smaller than that observed for $Ni^{2+}$ (Figure 3d). The strongest quenching of $Cr^{3+}$ emission was obtained for $MgGa_2O_4$, for which the intensity at 573 K decreased to approximately 35% of its initial value at 93 K. Conversely, $ZnAl_2O_4$ exhibited remarkable thermal stability, maintaining approximately the same $Cr^{3+}$ emission intensity at 573 K as at 93 K. Owing to the pronounced temperature dependence of $Ni^{2+}$ luminescence, the thermal quenching behavior was further quantified using the $T_{50}$ parameter, defined as the temperature at which the emission intensity decreases to 50% of its value at 93 K. The obtained $T_{50}$ values revealed two distinct composition-dependent trends (Figure 3f). First, the samples containing exclusively $Ga^{3+}$ exhibited higher $T_{50}$ values than their $Al^{3+}$-based counterparts, whereas the compositions containing equal amounts of $Al^{3+}$ and $Ga^{3+}$ generally displayed intermediate values. Second, the influence of the $Mg^{2+}/Zn^{2+}$ ratio depended strongly on the $Al^{3+}/Ga^{3+}$ composition. For the Al-only series, $MgAl_2O_4$ and $Mg_{0.5}Zn_{0.5}Al_2O_4$ exhibited almost similar $T_{50}$ values of approximately 200 K, whereas $ZnAl_2O_4$ showed a slightly higher value of approximately 230 K. Interestingly, the opposite trend was observed for the Ga-only series, where the highest $T_{50}$ was obtained for $MgGa_2O_4$ (350 K), followed by $Mg_{0.5}Zn_{0.5}Ga_2O_4$ (310 K), while $ZnGa_2O_4$ exhibited the lowest value of 290 K. A similar tendency was observed for the samples containing equal proportions of $Al^{3+}$ and $Ga^{3+}$, with $ZnAlGaO_4$ displaying a lower $T_{50}$ value of 250 K. These contrasting trends suggest that the thermal stability of $Ni^{2+}$ emission is strongly influenced by the combined effects of the host composition and local coordination environment. In particular, composition-dependent changes in cation distribution, crystal-field strength, lattice rigidity, and electron-phonon coupling may modify the efficiency of thermally activated nonradiative relaxation processes. The different thermal responses of $Cr^{3+}$ and $Ni^{2+}$ ions also resulted in pronounced changes in their relative emission intensities. To evaluate these effects, the luminescence intensity ratio (*LIR*) was defined as follows:

$$LIR_1 = \frac{\int\limits_{1000nm}^{1600nm} I(Ni^{2+} : {}^3T_2 \rightarrow {}^3A_2)d\lambda}{\int\limits_{600nm}^{800nm} I(Cr^{3+} : {}^2E \rightarrow {}^4A_2)d\lambda} \qquad \textbf{(3)}$$

The temperature dependence of $LIR_1$ revealed substantial differences among the investigated compositions (Figure 3g). For the Al-only series, a nearly identical, monotonic decrease in $LIR_1$ was observed for all samples, indicating a relatively weak influence of the $Mg^{2+}/Zn^{2+}$ ratio on their ratiometric response. In contrast, the Ga-only series exhibited a pronounced dependence on the $Mg^{2+}/Zn^{2+}$ composition. Specifically, a 50% reduction in *LIR* was reached at approximately 280 K for $ZnGa_2O_4$, 320 K for $Mg_{0.5}Zn_{0.5}Ga_2O_4$, and 450 K for $MgGa_2O_4$. For the compositions containing equal amounts of $Al^{3+}$ and $Ga^{3+}$, $ZnAlGaO_4$ exhibited behavior similar to that of $ZnGa_2O_4$, whereas $MgAlGaO_4$ reached a 50% reduction in $LIR_1$ at a considerably higher temperature of approximately 350 K. Overall, the $T_{50}$ values determined from the $LIR_1$ response followed trends comparable to those obtained for $Ni^{2+}$ emission, with the main differences occurring within the Ga-only series. Interestingly, several compositions exhibited a nonmonotonic $LIR_1$ response at lower temperatures, characterized by an initial increase followed by a gradual decrease upon further heating. For $ZnGa_2O_4$, this effect was relatively weak, resulting in an almost constant $LIR_1$ up to approximately 200 K. A more pronounced initial enhancement was observed for the composition containing equal amounts of $Al^{3+}$ and $Ga^{3+}$, with $LIR_1$ increasing up to approximately 150 K. The most significant effect was recorded for $MgGa_2O_4$, where $LIR_1$ increased by approximately 30% up to 300 K before decreasing at higher temperatures. Such behavior may arise from the different temperature dependences of $Cr^{3+}$ and $Ni^{2+}$ emission efficiencies, potentially combined with thermally induced changes in the $Cr^{3+} \rightarrow Ni^{2+}$ energy-transfer efficiency. The strong dependence of this effect on host composition further suggests that the local crystal-field environment and cation distribution play important roles in governing the competition between radiative and nonradiative relaxation pathways.

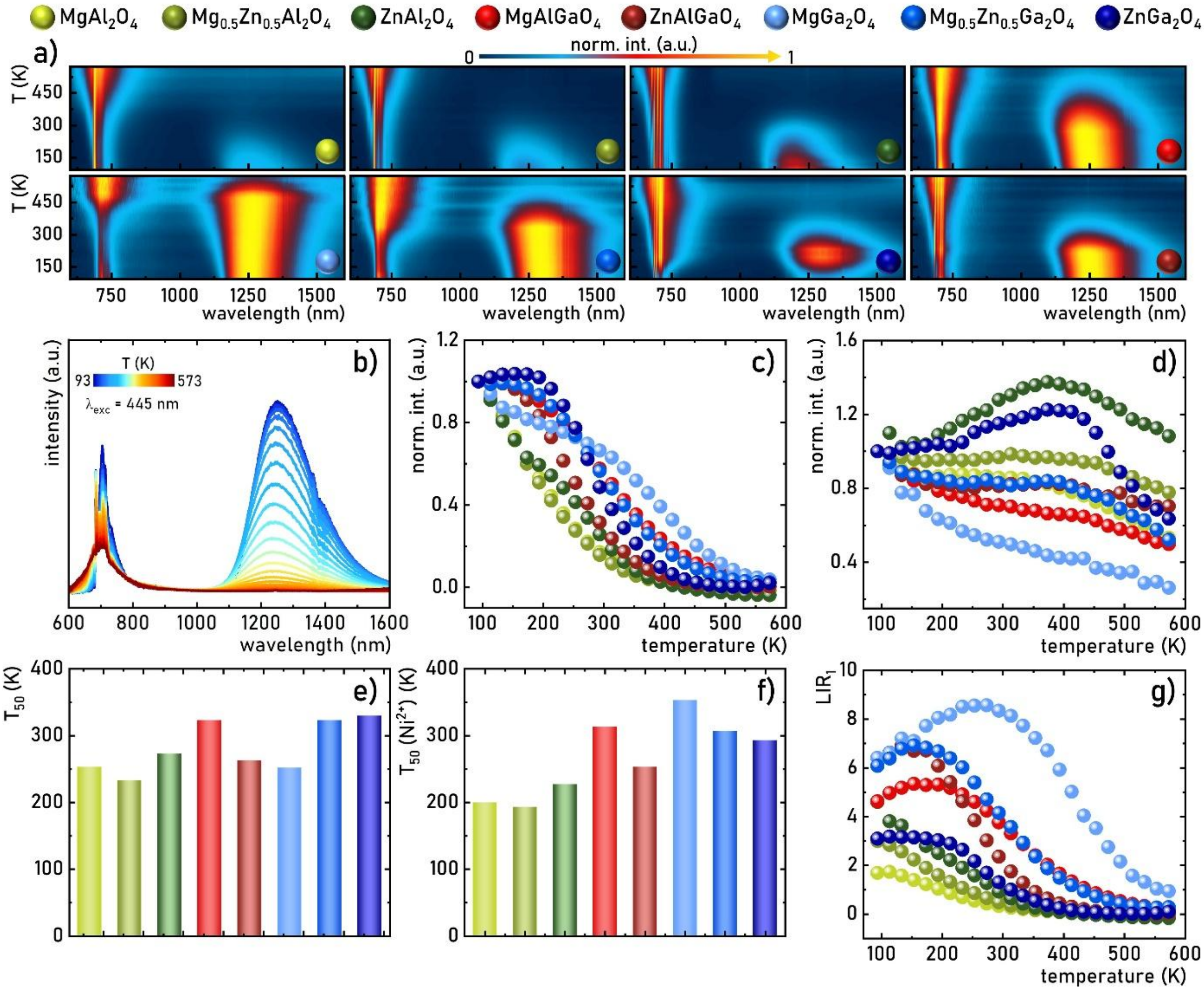

**Figure 3.** Temperature-dependent 2D emission maps for $Mg_{1-x}Zn_xAl_{2-y}Ga_yO_4$:$Cr^{3+}$, $Ni^{2+}$ ($\lambda_{exc}$ = 445 nm) - a). Emission spectra of $ZnAlGaO_4$:$Cr^{3+}$, $Ni^{2+}$ recorded as a function of temperature - b). Thermal evolution of $Cr^{3+}$ - c) and $Ni^{2+}$ - d) emission intensities, $T_{50}$ ($Cr^{3+}$+ $Ni^{2+}$) -e), $T_{50}$ ($Ni^{2+}$) - f) and $LIR_1$ - g), for $Mg_{1-x}Zn_xAl_{2-y}Ga_yO_4$:$Cr^{3+}$, $Ni^{2+}$.

As evidenced by the temperature-dependent emission spectra, an increase in temperature affects not only the overall luminescence intensities of $Cr^{3+}$ and $Ni^{2+}$ ions but also their spectral profiles. In the case of $Cr^{3+}$, changes in the relative contributions of the narrow- and broadband emission components are observed, whereas for $Ni^{2+}$, the thermal evolution of the broad $^3T_2 \rightarrow {}^3A_2$ emission band leads to a redistribution of luminescence intensity across different spectral regions. Consequently, these spectral changes enable ratiometric temperature determination based on the emission of a single optically active ion. The thermometric performance of all investigated spinels was further evaluated using three luminescence intensity ratios (*LIR*s), exploiting the spectral redistribution within the emission bands of individual $Cr^{3+}$ and $Ni^{2+}$ ions, as well as the different thermal responses of their respective emissions. The spectral ranges selected for the calculation of the individual *LIR*s are schematically indicated in Figure 4a. Accordingly, the *LIR*s were defined as follows:

$$LIR_2 = \frac{\int\limits_{660nm}^{690nm} I(Cr^{3+} : {}^{2}E \rightarrow {}^{4}A_2)d\lambda}{\int\limits_{735nm}^{755nm} I(Cr^{3+} : {}^{2}E \rightarrow {}^{4}A_2)d\lambda} \qquad \textbf{(4)}$$

$$LIR_3 = \frac{\int\limits_{735nm}^{755nm} I(Cr^{3+} : {}^{2}E \rightarrow {}^{4}A_2)d\lambda}{\int\limits_{1230nm}^{1250nm} I(Ni^{2+} : {}^{3}T_2 \rightarrow {}^{3}A_2)d\lambda} \qquad \textbf{(5)}$$

$$LIR_4 = \frac{\int\limits_{1230nm}^{1250nm} I(Ni^{2+} : {}^{3}T_2 \rightarrow {}^{3}A_2)d\lambda}{\int\limits_{1110nm}^{1130nm} I(Ni^{2+} : {}^{3}T_2 \rightarrow {}^{3}A_2)d\lambda} \qquad \textbf{(6)}$$

$LIR_2$ (Figure 4b) based exclusively on the emission of $Cr^{3+}$ ions, decreases progressively with increasing temperature for most of the investigated spinels. However, for $MgAl_2O_4$ and $Mg_{0.5}Zn_{0.5}Al_2O_4$, an increase in $LIR_2$ is observed above approximately 300 K, whereas $ZnGa_2O_4$ exhibits an initial increase followed by a gradual decrease at higher temperatures. Consequently, for these three compositions, the thermometric analysis was restricted to narrower temperature intervals to ensure a monotonic dependence of $LIR_2$ on temperature and, thus, unambiguous temperature determination. The most pronounced thermal evolution of $LIR_2$ was observed for $MgGa_2O_4$, for which its value decreased from 18.8 at 93 K to 1.21 at 473 K. Based on the obtained calibration curves, the relative sensitivity ($S_R$) was determined according to the following equation:

$$S_R = \frac{1}{X}\frac{\Delta X}{\Delta T}100\% \qquad \textbf{(7)}$$

where $X$ denotes the temperature-dependent luminescence parameter and $\Delta X / \Delta T$ represents its rate of change with temperature. Among the investigated compositions, $MgGa_2O_4$ exhibits the highest $S_{R2}$, reaching 1.13% $K^{-1}$ at 218 K, followed by $Mg_{0.5}Zn_{0.5}Ga_2O_4$, with a $S_{RMAX}$ of approximately 0.78% $K^{-1}$ around 150 K (Figure 4e). Generally, aluminate spinels exhibit lower $S_R$ than their gallate counterparts, with $ZnGa_2O_4$ being a notable exception, while spinels containing both $Al^{3+}$ and $Ga^{3+}$ ions exhibit intermediate thermometric performance. These results demonstrate the strong influence of the host composition on the thermal evolution of the $Cr^{3+}$ emission profile. A distinctly different thermal response is observed for $LIR_3$, which exploits the emission intensity ratio of $Cr^{3+}$ and $Ni^{2+}$ ions (Figure 4c). For $MgAlGaO_4$, $ZnAlGaO_4$, and $Mg_{0.5}Zn_{0.5}Ga_2O_4$, $LIR_3$, initially increases with temperature, reaching a maximum within the 150-190 K range, followed by a pronounced decrease. In the case of $MgGa_2O_4$, the maximum is shifted towards substantially higher temperatures (approximately 270 K). For the remaining compositions, a predominantly monotonic decrease in $LIR_3$ is observed throughout the investigated temperature range. Compared with $LIR_2$, the use of $LIR_3$ enables substantially higher $S_R$ to be achieved, particularly in the higher temperature region (Figure 4f). The highest $S_{R3}$ values were obtained for Zn-containing spinels, reaching approximately 2.0% $K^{-1}$ at 350 K for $ZnAl_2O_4$ and 1.87% $K^{-1}$ at approximately 440 K for $ZnAlGaO_4$. Interestingly, despite exhibiting the highest sensitivity when $LIR_2$ is employed, $MgGa_2O_4$ shows comparatively moderate thermometric performance when $LIR_2$ is used, highlighting the importance of selecting an appropriate spectroscopic readout for a given host composition. In contrast to $LIR_3$, the thermometric approach based exclusively on the emission of $Ni^{2+}$ ions ($LIR_4$) provides the highest $S_R$ in the low-temperature region (Figure 4g). For most compositions, $LIR_4$ increases with temperature, although a non-monotonic thermal dependence is observed for $ZnAl_2O_4$ (Figure 4d). The highest $S_R$ values were obtained predominantly for gallate-based spinels, with $Mg_{0.5}Zn_{0.5}Ga_2O_4$ exhibiting a maximum of approximately 2.5% $K^{-1}$ at 130 K. With increasing temperature, a gradual decrease in $S_{R4}$ is observed for most compositions. Importantly, the three investigated ratiometric approaches exhibit complementary thermometric characteristics, with their $S_{RMAX}$ occurring in different temperature regions. While $LIR_4$ provides superior thermometric performance at low temperatures, $LIR_3$ enables enhanced sensitivities at elevated temperatures, and $LIR_3$ offers an alternative readout based exclusively on $Cr^{3+}$ emission, particularly effective in $MgGa_2O_4$ at intermediate temperatures. These results demonstrate that the thermometric performance of $Cr^{3+}$, $Ni^{2+}$ co-doped spinels can be tailored not only through compositional engineering of the host material but also through the appropriate selection of the spectroscopic readout, enabling the design of luminescent thermometers optimized for a targeted operating temperature range.

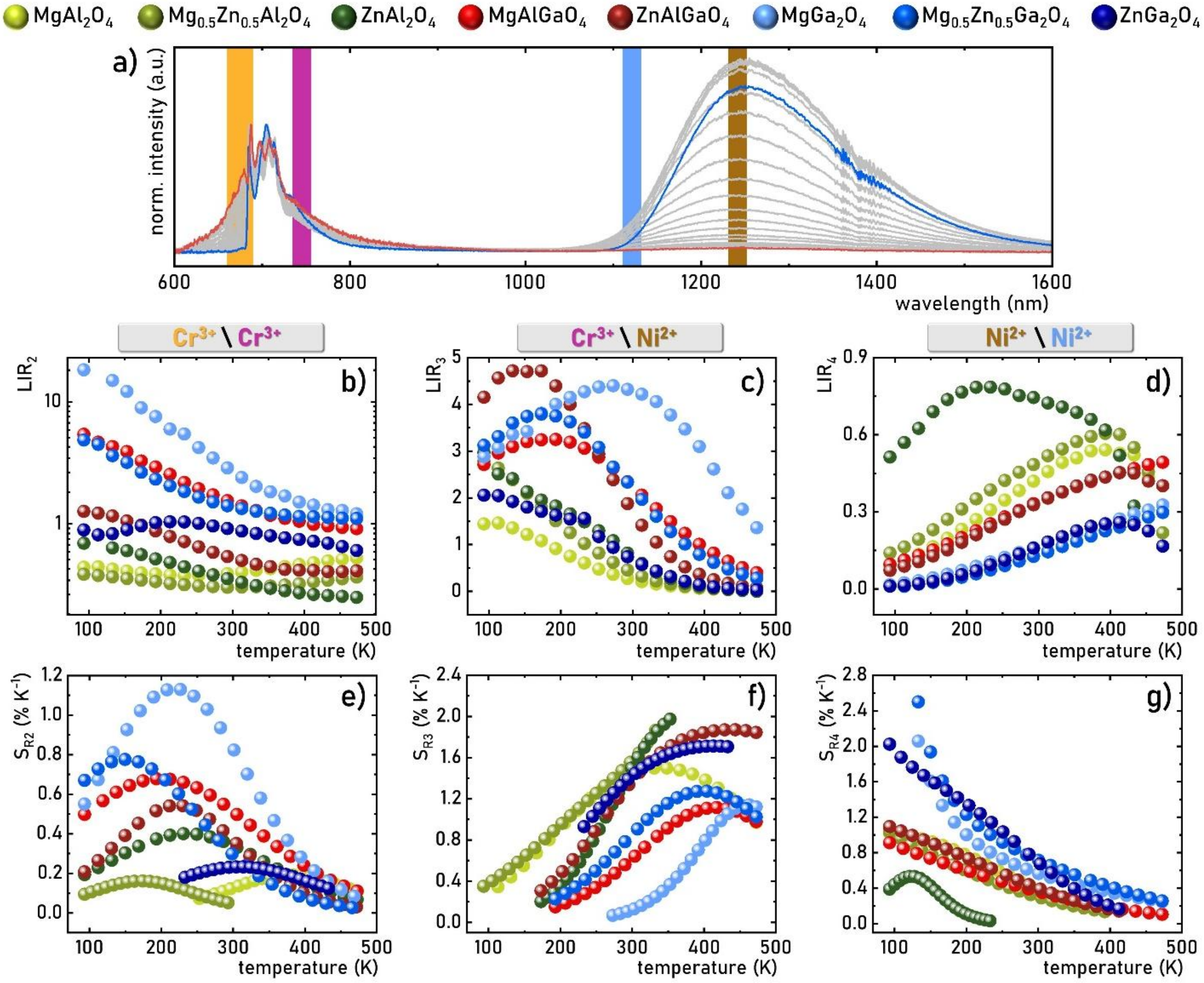

**Figure 4.** Temperature-dependent emission spectra of $ZnAlGaO_4$:$Cr^{3+}$, $Ni^{2+}$ (blue line denotes 93 K and red one - 473 K) - a). Thermal evolution of $LIR_2$ - b), $LIR_3$ - c), $LIR_4$ - d) and corresponding $S_{R2}$ - e), $S_{R3}$ - f) and $S_{R4}$ - g) for all investigated samples.

The luminescence decay kinetics of $Cr^{3+}$ and $Ni^{2+}$ were investigated as a function of temperature for all studied compositions. As illustrated by the representative example of $ZnAlGaO_4$ (Figures 5a and b), an increase in temperature leads to a progressive shortening of the lifetimes of excited states of both $Cr^{3+}$ and $Ni^{2+}$ ions (all decay curves are available in SI in Figures S4 and S5). Moreover, the decay profiles of both ions deviate from single-exponential behavior. The latter can be associated with the distribution of local structural environments experienced by the luminescent ions, arising from the coexistence of $Al^{3+}$ and $Ga^{3+}$ cations within the spinel structure. Furthermore, the partial inversion of some of the investigated spinels may introduce additional local structural distortions, resulting in a distribution of luminescence decay rates.[16,27,35] The average decay times were determined for both $Cr^{3+}$ and $Ni^{2+}$ ions (Figures 5c and d). Although a decrease in the $\tau_{avr}$ with increasing temperature is observed for both ions in all investigated compositions, the magnitude and temperature dependence of this variation are strongly affected by the host composition. In the case of $Cr^{3+}$, the most pronounced differences between individual compositions are observed in the low-temperature range, with $ZnAl_2O_4$ and $Mg_{0.5}Zn_{0.5}Al_2O_4$ exhibiting considerably longer $\tau_{avr}$ than the remaining spinels. In contrast, the differences in the $\tau_{avr}$ of $Ni^{2+}$ at low temperatures are less pronounced. For both luminescent ions, the differences between individual compositions gradually diminish at elevated temperatures, which can be associated with the increasing contribution of thermally activated nonradiative relaxation processes.

To quantitatively assess the influence of the spinel composition on thermometric performance $S_A$ and $S_R$ were determined (Figures 5e-h), according to Eq, 7 and to Eq 8, below:

$$S_A = \frac{\Delta\tau_{avr}}{\Delta T} \qquad \textbf{(8)}$$

where $\Delta\tau_{avr}$ denotes the temeperature-dependent $\tau_{avr}$ and its change in temperature $\Delta T$. The highest $S_{AMAX}$ values were obtained for $ZnAl_2O_4$ and $Mg_{0.5}Zn_{0.5}Al_2O_4$, reaching 0.01642 and 0.01406 $K^{-1}$, respectively (Figures 5e and f). In contrast, the lowest values were obtained for $Mg_{0.5}Zn_{0.5}Ga_2O_4$ and $ZnGa_2O_4$, reaching 0.00846 and 0.00963 $K^{-1}$, respectively. While the incorporation of Zn favors higher $S_{AMAX}$ in the aluminates and mixed $Al^{3+}/Ga^{3+}$ spinels, an opposite tendency is observed for the gallates, highlighting the complex interplay between the $Mg^{2+}/Zn^{2+}$ and $Al^{3+}/Ga^{3+}$ ratios in determining the thermometric performance. Particularly noteworthy is the influence of the $Mg^{2+}/Zn^{2+}$ ratio on the temperature at which $S_{AMAX}$ is reached. For spinels containing exclusively Zn, $S_{AMAX}$ is achieved at considerably higher temperatures, ranging from 368 to 383 K, whereas for Mg-containing and mixed $Mg^{2+}/Zn^{2+}$ spinels, the corresponding temperatures are confined to a relatively narrow range of 242-263 K. This systematic shift demonstrates that the substitution of Mg with Zn provides an effective means of adjusting the temperature range of the highest absolute sensitivity.

Regarding $S_R$, the gallates generally exhibit lower $S_{RMAX}$ values than the aluminates and mixed Al/Ga spinels (Figures 5 g and h). For instance, $S_{RMAX}$ increases from 0.98% $K^{-1}$ for $ZnGa_2O_4$ to 1.17% $K^{-1}$ for $ZnAl_2O_4$. Furthermore, irrespective of the Al/Ga ratio, the presence of Mg favors higher $S_{RMAX}$ compared to the corresponding Zn-based spinels. For the aluminates and mixed Al/Ga spinels, $S_{RMAX}$ continues to increase throughout the investigated temperature range, with the highest values being reached at its upper limit of 573 K. Among all investigated compositions, $MgAlGaO_4$ exhibits the highest relative sensitivity, reaching approximately 1.44% $K^{-1}$. In contrast, for the gallates, distinct maxima in the temperature dependence of $S_{RMAX}$ are observed within the investigated temperature range, with values of 1.06, 1.01, and 0.98% $K^{-1}$ for $MgGa_2O_4$, $Mg_{0.5}Zn_{0.5}Ga_2O_4$, and $ZnGa_2O_4$, respectively. Interestingly, increasing the Zn content in the gallate structure results in a progressive decrease in $S_{RMAX}$, accompanied by a systematic shift of its position toward higher temperatures. The differences in the compositional dependence of $S_A$ and $S_R$ arise from the fact that, unlike absolute sensitivity, relative sensitivity accounts for the magnitude of the luminescence lifetime itself. Consequently, a higher absolute sensitivity does not necessarily translate into a higher relative sensitivity.

The obtained results demonstrate that compositional engineering of spinel hosts through the simultaneous modification of the Mg/Zn and Al/Ga ratios enables control over both the magnitude of thermometric sensitivity and the temperature range of optimal thermometric performance. This compositional flexibility provides an effective strategy for tailoring lifetime-based luminescent thermometers to the requirements of specific applications.

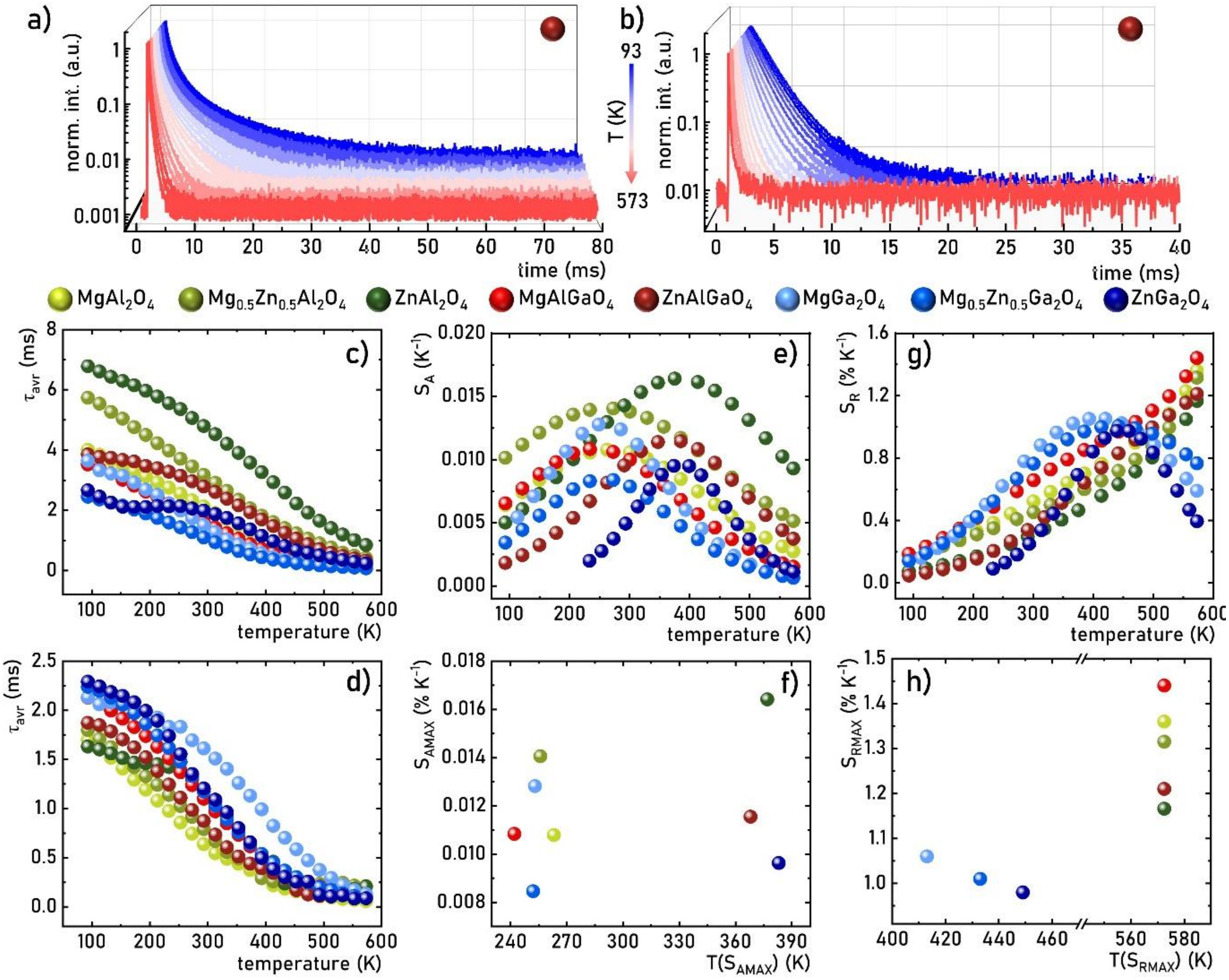

**Figure 5.** Temperature-dependent luminescence decay profiles of $ZnAlGalO_4{:}Cr^{3+}$, $Ni^{2+}$ measured for $Cr^{3+}$ - a) and $Ni^{2+}$ - b) emission. Thermal evolution of $\tau_{avr}$ for $Cr^{3+}$ - c) and $Ni^{2+}$ - d). $S_A$ as a function of temperature - e), with a comparison of $S_{AMAX}$ values - f) for $Mg_{1-x}Zn_xAl_{2-y}Ga_yO_4{:}Cr^{3+}$, $Ni^{2+}$ compositions. $S_{RMAX}$ as a function of temperature - g), and comparison of $S_{RMAX}$ and $T(S_{RMAX})$ values for all investigated samples - h).

## Conclusions

The studies performed for $Mg_{1-x}Zn_xAl_{2-y}Ga_yO_4$ spinels co-doped with $Cr^{3+}$ and $Ni^{2+}$ revealed a strong dependence of their luminescence properties on both the Mg/Zn and Al/Ga ratios. Interestingly, the substitution of $Mg^{2+}$ by $Zn^{2+}$ resulted in opposite changes in the spectral position of the $Ni^{2+}$ emission band for aluminate and gallate spinels. Similar differences were observed in the thermal quenching behavior of $Ni^{2+}$ emission. These observations suggest that the spectroscopic properties of the incorporated ions cannot be explained solely in terms of ionic size but should also be considered in relation to the cation distribution within the spinel structure.

The choice of the host composition was found to be particularly important for optimizing the thermometric response. However, the compositional dependence of the relative sensitivity differed considerably depending on the luminescence parameter employed for temperature determination. While $MgGa_2O_4$ exhibited the highest relative sensitivity of 1.13% $K^{-1}$ at 218 K for the *LIR* based solely on $Cr^{3+}$ emission, the use of $Ni^{2+}$ emission allowed a considerably higher sensitivity of 2.5% $K^{-1}$ to be obtained for $Mg_{0.5}Zn_{0.5}Ga_2O_4$ at 130 K. At higher temperatures, more favorable thermometric properties were obtained by combining the emissions of both ions, with relative sensitivities reaching 2.0% $K^{-1}$ at 350 K for $ZnAl_2O_4$ and 1.87% $K^{-1}$ at approximately 440 K for $ZnAlGaO_4$.

A different compositional dependence was observed for thermometry based on luminescence decay kinetics. The replacement of $Mg^{2+}$ by $Zn^{2+}$ shifted the maximum absolute sensitivity from approximately 250 K to temperatures above 360 K in the exclusively Zn-containing spinels. On the other hand, the presence of $Mg^{2+}$ generally favored higher relative sensitivities, with the highest value of 1.44% $K^{-1}$ obtained for $MgAlGaO_4$ at 573 K.

Therefore, the selection of the spinel composition should be dictated not only by the desired operating temperature range but also by the spectroscopic approach used for temperature determination. The possibility of modifying both the Mg/Zn and Al/Ga ratios, together with the availability of several thermometric parameters associated with $Cr^{3+}$ and $Ni^{2+}$ emissions, offers considerable flexibility in designing luminescent thermometers. Furthermore, the large spectral separation between the emissions of both ions makes these materials particularly interesting for the further development of ratiometric temperature imaging in the NIR spectral region.

## Conflict of Interest

The authors declare no competing financial or commercial interests.

## Acknowledgements

This work was supported by National Science Center Poland (NCN) under project No. 2023/49/N/ST5/01020. Authors acknowledge support within the NAWA-MOST project BPN/BCH/2025/1/00006/U/00001.